\documentclass[10pt, aps,prl,twocolumn,floatfix,superscriptaddress,showpacs,longbibliography]{revtex4-2}
 
\usepackage{amssymb, amsmath, color}

\usepackage[T1,T2A]{fontenc}
\usepackage[utf8]{inputenc}

\usepackage[dvipsnames]{xcolor}
\usepackage{xcolor}
\usepackage{graphicx}
\usepackage{amsmath,amssymb}
\usepackage{dcolumn}
\usepackage{hyperref}
\usepackage{ulem}
\usepackage{changes}

\hypersetup{colorlinks=true,
  citecolor=blue,
  urlcolor=blue,
  linkcolor=blue,
  }

\colorlet{Changes@Color}{blue}

\hypersetup{  colorlinks=true,
  citecolor=blue,
  urlcolor=blue,
  linkcolor=blue,
  }

\begin{document}

\title{Correlated disorder as the microscopic mechanism of subgap absorption in superconductors} 

\author{V.~D.~Neverov}

\affiliation{Moscow Institute of Physics and Technology, Dolgoprudny 141700, Russian Federation}
\affiliation{HSE University, Moscow 101000, Russian Federation}
\affiliation{National Research Nuclear University MEPhI, Moscow 115409, Russian Federation}

\author{B.~P.~Gorshunov}
\email{bpgorshunov@gmail.com}
\affiliation{Moscow Institute of Physics and Technology, Dolgoprudny 141700, Russian Federation}
\affiliation{HSE University, Moscow 101000, Russian Federation}

\author{A.~V.~Krasavin}
\email{avkrasavin@gmail.com}
\affiliation{National Research Nuclear University MEPhI, Moscow 115409, Russian Federation}
\affiliation{HSE University, Moscow 101000, Russian Federation}
\affiliation{Moscow Institute of Physics and Technology, Dolgoprudny 141700, Russian Federation}

\author{E.~S.~Zhukova}
\affiliation{Moscow Institute of Physics and Technology, Dolgoprudny 141700, Russian Federation}

\author{A.~V.~Terentiev}
\affiliation{Moscow Institute of Physics and Technology, Dolgoprudny 141700, Russian Federation}

\author{A.~Melentev}
\affiliation{Moscow Institute of Physics and Technology, Dolgoprudny 141700, Russian Federation}
\affiliation{HSE University, Moscow 101000, Russian Federation}

\author{V.~P.~Lenkov}
\affiliation{National Research Nuclear University MEPhI, Moscow 115409, Russian Federation}
\affiliation{HSE University, Moscow 101000, Russian Federation}

\author{M.~V.~Shibalov}
\affiliation{Institute of Nanotechnology of Microelectronics of RAS, Moscow 115487, Russian Federation}

\author{M.~A.~Tarkhov}
\affiliation{Institute of Nanotechnology of Microelectronics of RAS, Moscow 115487, Russian Federation}
\affiliation{Moscow Institute of Physics and Technology, Dolgoprudny 141700, Russian Federation}

\author{V.~S.~Stolyarov}
\email{stolyarov.vs@phystech.edu}
\affiliation{Moscow Institute of Physics and Technology, Dolgoprudny 141700, Russian Federation}
\affiliation{HSE University, Moscow 101000, Russian Federation}

\author{A.~Vagov}
\email{av.vagov@hse.ru}
\affiliation{HSE University, Moscow 101000, Russian Federation}

\begin{abstract}
Subgap optical absorption is widely observed in disordered superconductors with the conventional $s$-wave pairing, yet its microscopic origin is still not clear. Here, we show that superconducting inhomogeneity alone is insufficient to produce subgap absorption and identify spatial correlations of disorder as the key ingredient. Microscopic calculations demonstrate that strong uncorrelated disorder, despite producing a broad distribution of the local pairing amplitude, preserves the Mattis–Bardeen absorption threshold. Spatially correlated disorder, by contrast, creates extended regions of suppressed superconductivity that host low-energy quasiparticle states enabling optical transitions below the threshold. A model combining correlated and uncorrelated disorder reproduces the measured terahertz absorption spectrum of NbN films, including its subgap tail, and yields a disorder correlation length consistent with the characteristic domain size observed by transmission electron microscopy (TEM). Our results establish the disorder correlation length as a key microscopic parameter controlling subgap electrodynamics and suggest terahertz spectroscopy as a quantitative probe of mesoscopic disorder characteristics.
\end{abstract}

\maketitle
According to the conventional Mattis--Bardeen theory \cite{Mattis1958} and its extension to  disordered materials by Zimmermann {\it et al.} \cite{Zimmermann1991}, the absorption spectrum of an $s$-wave superconductor in the low-temperature limit exhibits a sharp threshold at the energy $E_t = 2 \Delta$, with $\Delta$ being the pairing amplitude. Below $E_t$, often referred to as the Mattis--Bardeen (MB) threshold, absorption should vanish. In striking contrast to this prediction, experiments conducted over several decades have consistently revealed a pronounced tail in the absorption spectrum extending below the MB threshold -- the so-called subgap absorption. It was observed in a broad range of materials, including Nb \cite{Pronin1998}, NbN \cite{Sherman2015, Cheng2016, Wang2026}, MoN \cite{Simmendinger2016}, MoRe \cite{2023_Zhukova,2026_Terentiev}, granular Al \cite{Bachar2014, Pracht2016, LevyBertrand2019}, TiN \cite{Coumou2013}, and TiV alloys \cite{Pandey2026}, and many others compounds \cite{PhysRevB.82.100506,PhysRevB.98.140506}. Despite extensive theoretical efforts, the microscopic origin of this ubiquitous phenomenon remains controversial.

Many works have attributed this effect to disorder-induced spatial inhomogeneities in the superconducting state \cite{Hong2013, Cheng2016, Bolle2026, Wang2026, PhysRevB.93.144511}. However, conventional microscopic BCS theory in the presence of strong disorder \cite{Seibold2017} predicts the MB threshold even when the superconducting state is inhomogeneous, with the only modification being that the threshold is set by the spatially averaged pairing amplitude $\overline{\Delta}$. Alternatively, subgap absorption may arise from collective excitations of the superconducting condensate, such as phase and Higgs modes \cite{Sherman2015, Fan2022, Sharma2026, Khvalyuk2026}. Their contribution, however, is relatively weak and largely confined to frequencies $\omega \ll 2\Delta$ (with $\hbar=1$), and thus cannot account for the large absorption immediately below the MB threshold.

In this work, we demonstrate that subgap absorption results from spatial correlations in the disorder potential. Whereas a strong but uncorrelated disorder preserves a sharp MB absorption threshold, the correlations give rise to a gradually decaying subgap tail. The underlying mechanism is the formation of extended regions of suppressed superconducting pairing that host low-energy quasiparticle states, reducing the spectral superconducting gap $E_G $ below the average pairing amplitude $\overline{\Delta}$ and thereby reversing the usual relation $E_G \ge \overline{\Delta}$ for uncorrelated disorder \cite{Ghosal2001}. We compare microscopic calculations for the optical conductivity with our experimental results for strongly disordered NbN films and show that the correlation-related mechanism quantitatively reproduces the measured absorption spectrum. This confirms that spatial correlations in the disorder potential can control superconducting optical response below the MB threshold and that terahertz (THz) spectroscopy can be employed to reveal such correlations.

\begin{figure*}
\centering \includegraphics[width=0.9\textwidth]{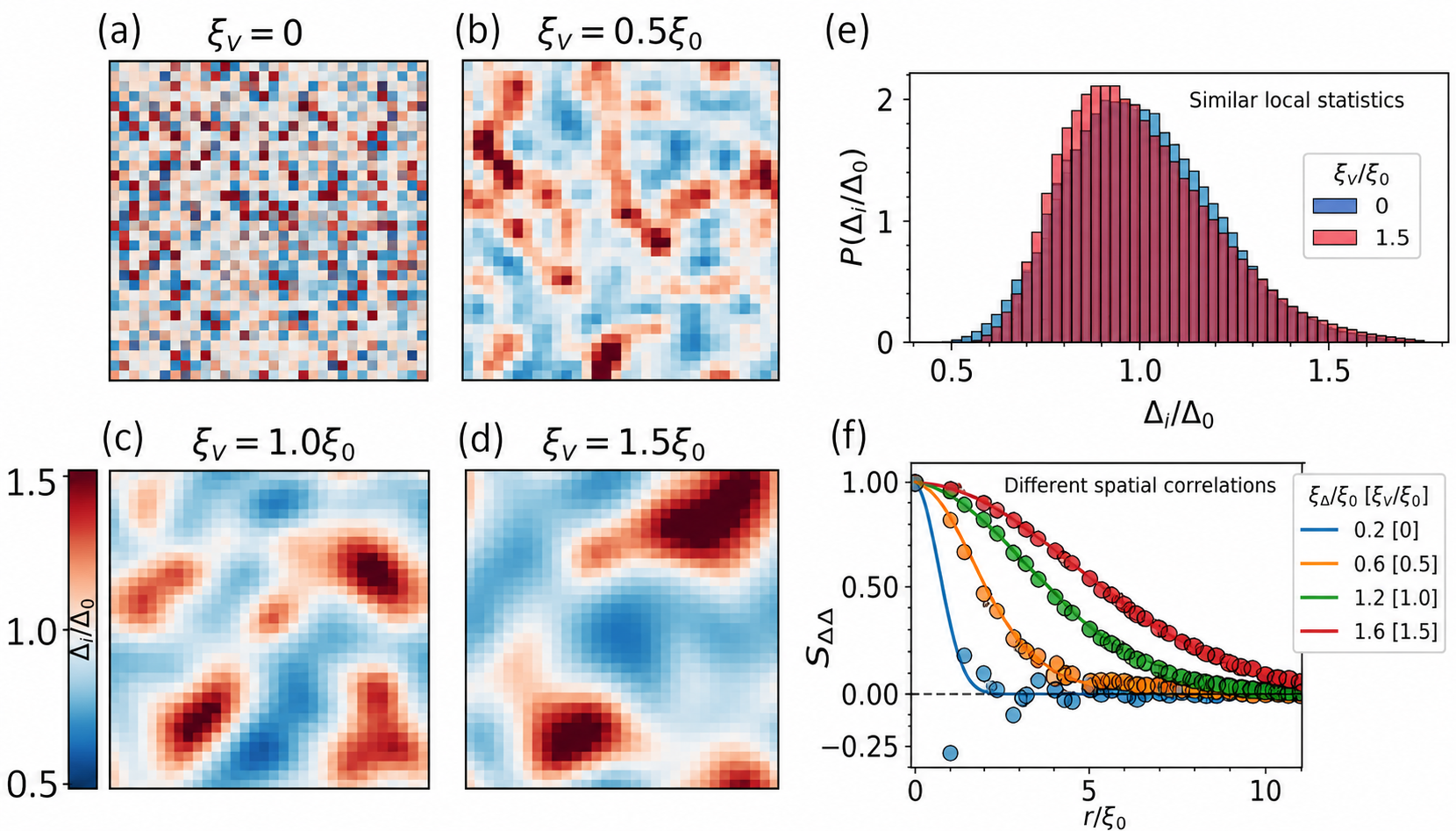}
\caption{
Panels (a-d) give representative spatial profiles of the pairing amplitude $\Delta$ calculated for disorder potential with the correlation length $\xi_V=0$ (a), $0.5\xi_0$ (b), $1.0\xi_0$ (c), and $1.5\xi_0$ (d); $\xi_0$ is the BCS coherence length in the presence of uncorrelated disorder with the same amplitude. Panel (e) shows histogram $P(\Delta/\Delta_0)$ of the pairing-amplitude distribution obtained for $\xi_V=0$ (blue) and $\xi_V=1.5\xi_0$ (red); the scaling $\Delta_0$ is the sample-averaged pairing amplitude for uncorrelated disorder.  Panel (f) shows radial dependence of the pairing-amplitude correlation function, $S_{\Delta\Delta}({\bf r}_i, {\bf r}_j) = \overline{\Delta_i \Delta_j } - \overline{\Delta}^2$,
evaluated for several values of the disorder correlation length $\xi_V$. Solid lines show the Gaussian fit $\exp(-r^2/\xi_\Delta^2)$, where $\xi_\Delta$ is the pairing correlation length given in the legend box.
}
\label{fig:Fig1}
\end{figure*}

Our theoretical analysis is based on numerical solutions of the microscopic Bogoliubov–de Gennes (BdG) equations of a disordered $s$-wave superconductor with the mean-field Hamiltonian
\begin{multline}
H = -t \sum_{\langle i,j \rangle\sigma} c_{i\sigma}^\dagger c_{j\sigma}
+ \sum_{i \sigma} \left( V_i - \mu \right) n_{i \sigma}\\
+ \sum_i \left( \Delta_i c_{i\uparrow}^\dagger c_{i\downarrow}^\dagger + \text{H.c.} \right),
\label{eq}
\end{multline}
where $c_{i\sigma}$ are electron operators with spin $\sigma$ at the lattice site $i$, $t$ is the nearest-neighbor hopping amplitude, $n_{i\sigma}=c_{i\sigma}^\dagger c_{i\sigma}$ is the electron number operator, $\mu$ is the chemical potential, and $V_i$ is the disorder potential. The superconducting pairing amplitude $\Delta_i$ and $\mu$ are determined self-consistently using $\Delta_i = -U\langle c_{i\downarrow} c_{i\uparrow} \rangle$ and $N = \sum_{i, \sigma} \langle c_{i\sigma}^\dagger c_{i\sigma} \rangle$, with $U$ being the  pairing interaction and $N$ the number of electrons. In the calculations, we take $t=1$ fixing the energy scale of the problem and $a=1$ which defines the unit of length. The numerical parameters of the problem are assumed to be $n=0.5$ for the particle density and $U = 2$.

\begin{figure*}
\centering \includegraphics[width=0.99\textwidth]{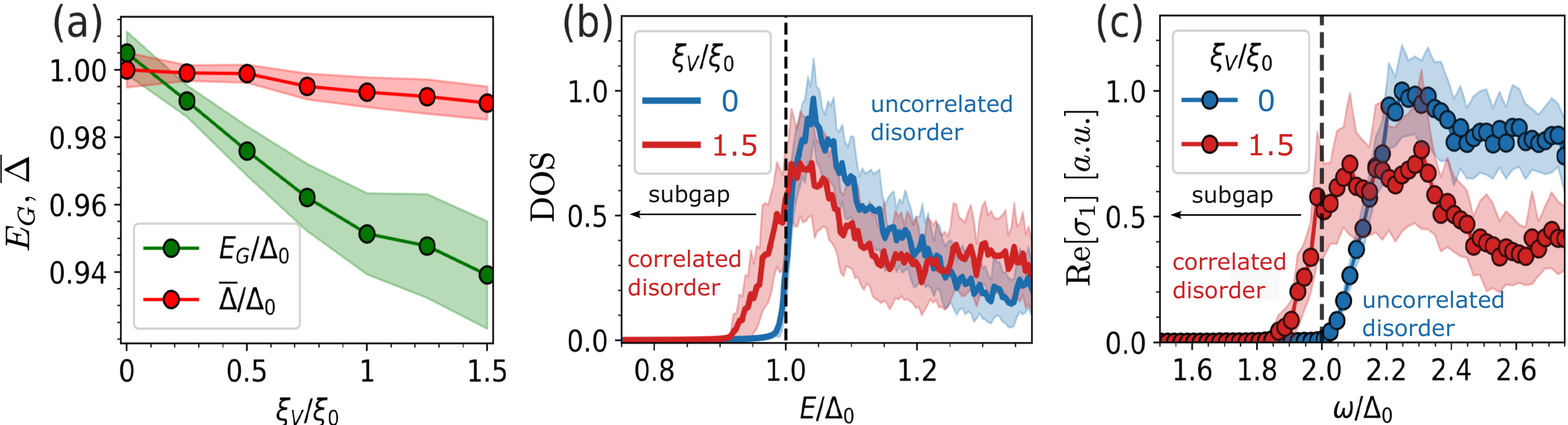}
\caption{ 
Panel (a) shows disorder-averaged spectral gap $E_G$ (green) and pairing amplitude $\overline{\Delta}$ (red), normalized by the average pairing amplitude $\Delta_0$ for uncorrelated disorder, plotted as functions of the disorder correlation length $\xi_V$. Shaded regions of the respective colors indicate the standard deviations over different disorder realizations. Panel (b) shows energy dependence of the single-particle DOS calculated for uncorrelated ($\xi_V = 0$, blue line) and correlated disorder ($\xi_V = 1.5\xi_0$, red line). Panel (c) shows real part of the optical conductivity, $\sigma_1$, calculated for uncorrelated (blue) and correlated (red) disorder (the latter is multiplied by a factor of six). The black dashed line indicates the MB threshold. For every value $\xi_V>0$, the results are averaged over $N=100$ independent disorder realizations.
}
\label{fig:Fig2}
\end{figure*}

The key ingredient of the model -- spatial correlations in the disorder potential -- is introduced using the Fourier filtering method~\cite{Makse1996}, where the disorder potential is generated in momentum space as $V(\mathbf{k}) = \eta(\mathbf{k}) f({\bf k})$, with $\eta(\mathbf{k})$ randomly drawn from a Gaussian distribution and $f({\bf k}) = \exp \left(-\xi_V^2k^2/8\right)$ being the filter function with correlation length $\xi_V$. The inverse Fourier transform yields random $V_j$ with the correlator $\overline{V_j V_{j^\prime}} \propto \exp \left(-|{\bf r}_j-{\bf r}_{j^\prime}|^2/\xi_V^2\right)$ (the overline denotes statistical averaging). The resulting $V_j$ are then shifted and rescaled to ensure the vanishing spatial average $\overline V_j = 0 $ and the desired amplitude $V = \overline{|V_j|}$. 

Figures \ref{fig:Fig1}(a--d) show the calculated spatial landscape of the pairing amplitude $\Delta_i$ for disorder potentials with several representative values of $\xi_V$ and the amplitude $V=0.25$. Note that the disorder is sufficiently strong to produce a spatially inhomogeneous distribution of $\Delta_i$ even for uncorrelated disorder ($\xi_V=0$); nevertheless, the system remains far from the localization regime \cite{Neverov2024}. 

Increasing $\xi_V$ strongly reorganizes the pairing landscape while leaving the local statistics of the pairing amplitude nearly unchanged. Indeed, the distribution $P(\Delta/\overline{\Delta})$ is only weakly affected by $\xi_V$ [Fig.~\ref{fig:Fig1}(e)], whereas the spatial correlations of $\Delta_j$  change dramatically [Fig.~\ref{fig:Fig1}(f)]. Correlated and uncorrelated disorder can therefore generate comparable local pairing inhomogeneity but organize it very differently in space. This provides a controlled setting for distinguishing between the role of spatial correlations and that of pairing inhomogeneity itself.

We now ask whether pairing inhomogeneities with similar local statistics but different spatial organization lead to distinct quasiparticle spectra and optical responses. A first indication comes from the relation between the average pairing amplitude $\Delta$ and the spectral gap $E_G$. In the Born-Anderson limit of weak, uncorrelated disorder, the superconducting state is homogeneous and $E_G = \Delta$. With increasing disorder strength, spatial inhomogeneity of the pairing amplitude develops, yielding $E_G > \overline \Delta$ \cite{Ghosal2001}. Remarkably, spatial correlations reverse this inequality: as $\xi_V$ increases, $E_G$ decreases substantially while $\overline \Delta$ remains nearly unchanged [Fig.~\ref{fig:Fig2}(a)]. This reduction of the spectral gap reflects the emergence of low-energy single-particle states in regions of suppressed pairing. Consistently, the density of states (DOS) shifts toward lower energies with increasing disorder correlations, as shown in Fig.~\ref{fig:Fig2}(b).

Similarly, the optical response provides a clear distinction between uncorrelated and correlated disorder. For uncorrelated disorder, ${\rm Re} [\sigma_1(\omega)]$ retains a sharp threshold at $E \simeq 2\overline \Delta$, despite pronounced spatial variations of $\Delta_j$ and the broad distribution $P(\Delta)$ shown in Fig.~\ref{fig:Fig1}(e). Thus, pairing inhomogeneity alone does not produce subgap absorption. In contrast, introducing spatial correlations generates finite optical weight below $2 \overline \Delta$ [Fig.~\ref{fig:Fig2}(c)]. Taken together, Figs.~\ref{fig:Fig1}(e) and \ref{fig:Fig2}(c) demonstrate that a broad distribution of local pairing amplitudes is insufficient to produce subgap absorption; the decisive ingredient is the spatial structuring of pairing inhomogeneity induced by disorder correlations.

\begin{figure*}
\centering \includegraphics[width=0.9\textwidth]{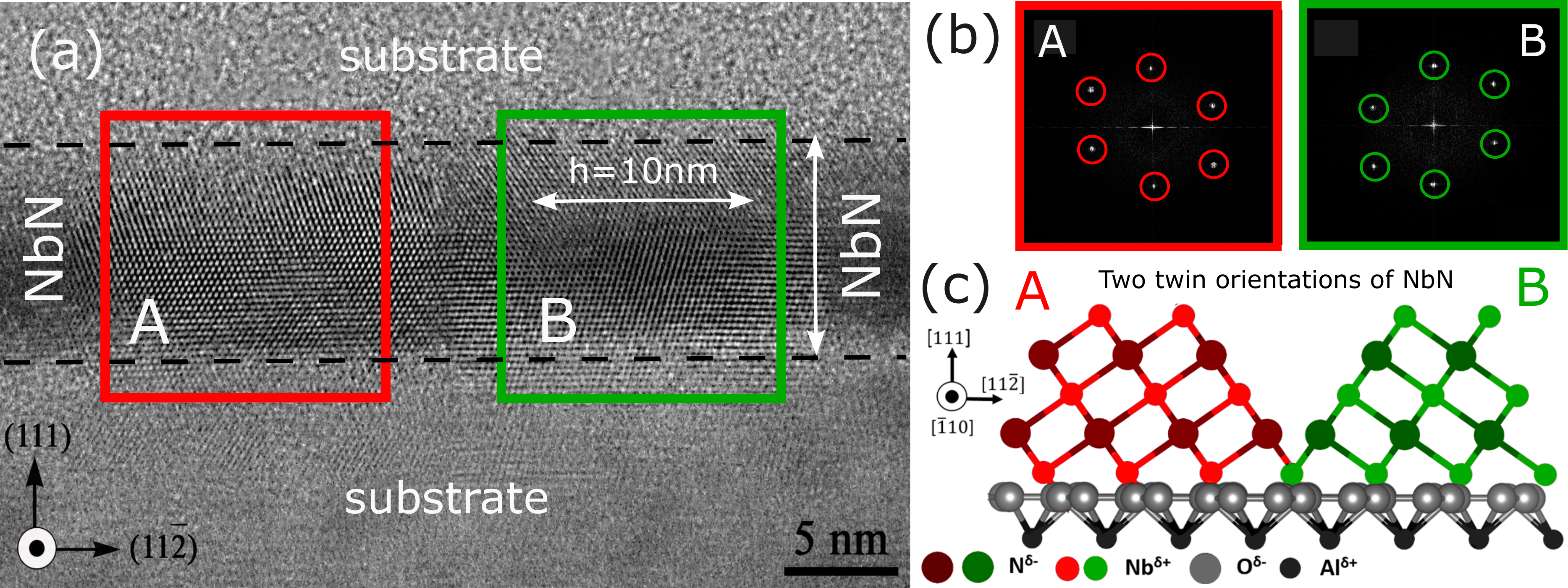}
\caption{Structural defects -- twins -- in thin epitaxial films of NbN grown on sapphire. Panel (a) shows TEM image  showing a polycrystalline $d\simeq 10$nm thick epitaxial film of cubic NbN grown on a hexagonal c-plane sapphire (001) substrate. The boundaries of the NbN film are depicted by dashed lines. Red and green squares labeled A and B indicate twins with different crystallographic orientations. Panel (b) shows XRR diffraction patterns corresponding to type A and B twins in panel (a); positions of Bragg peaks are encircled. Panel (c) illustrates the atomic structure of twins A and B. 
}
\label{fig:exp}
\end{figure*}

The mechanism can be understood on general grounds. In the absence of disorder correlations, the pairing amplitude $\Delta$ fluctuates on the shortest spatial scale of the system, set by the Fermi wavelength. Consequently, regions of suppressed pairing are too small to support quasiparticle states with energies below $\overline{\Delta}$. Spatial correlations introduce an additional length scale, $\xi_V$, producing extended regions of suppressed pairing that can host states with $E< \overline{\Delta}$. As $\xi_V$ increases, these regions grow in size, pushing the corresponding quasiparticle states to progressively lower energies. 

It is instructive to consider the limit $\xi_V \gg \xi_0$, which is opposite to the case of uncorrelated disorder. The system then effectively separates into spatially distinct superconducting regions, each characterized by a local pairing amplitude $\Delta$. The optical response can therefore be viewed as an average over the spectra of these regions, weighted by the distribution $P(\Delta)$ shown in Fig.~\ref{fig:Fig1}(e). This picture provides a microscopic rationale for Dynes-like phenomenology \cite{Dynes1978}, commonly used to describe subgap absorption. Within our framework, such phenomenology naturally arises when disorder is correlated over length scales much larger than $\xi_0$. Crucially, however, a broad $P(\Delta)$ alone is insufficient to generate subgap absorption: strong uncorrelated disorder can produce a comparably broad distribution of pairing amplitudes while preserving a sharp absorption threshold.

We now apply this theoretical framework to describe the THz response of NbN superconducting films, for which pronounced low-temperature subgap absorption has been reported \cite{Bolle2026}. Here, we performed measurements on two spectrometers, each comprising two parallel NbN films of thickness $d\simeq10$~nm, deposited by magnetron sputtering on opposite sides of a $0.4$~mm-thick sapphire substrate \cite{Akune1982,Villegier2009,Semenov2009}. This double-film geometry enhances the measurement sensitivity, facilitating the detection of weak subgap absorption. The real part of the optical conductivity was extracted from the complex transmission coefficient measured by time-domain THz spectroscopy over the frequency range $5-60$~cm$^{-1}$ [see Supplemental Material].

Disorder in the NbN films arises from two distinct sources associated with markedly different length scales: short-range compositional variations near the NbN/substrate interface and a granular structure associated with variations in the crystalline orientation of NbN. The latter is directly visible in the TEM image in Fig.~\ref{fig:exp}, which reveals alternating domains with two distinct crystalline orientations (twins), labeled A and B. These domains have a characteristic size of $h\sim 10$~nm, exceeding the superconducting coherence length $\xi_0 \sim 5$~nm. This scale is consistent with previously reported NbN grain sizes ranging from several to several tens of nanometers \cite{Lin2013} and provides a natural microscopic source of spatially correlated disorder \cite{Semenov2009,Noat2013}. Such alternating twin domains are intrinsic to NbN(111) growth unless one of the two orientations is selectively suppressed.

\begin{figure}
\centering \includegraphics[width=0.47\textwidth]{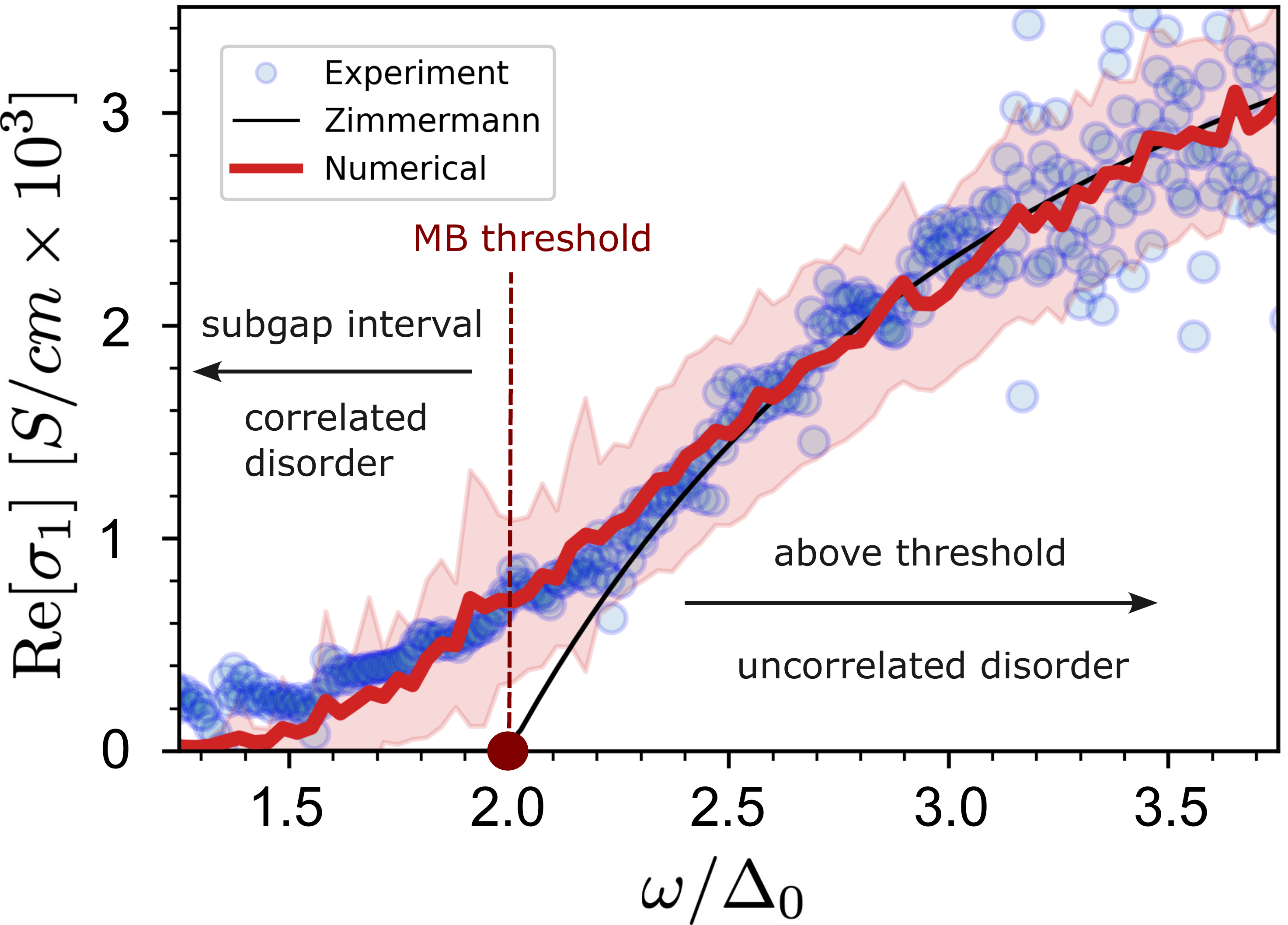}
\caption{
Experimentally measured (blue circles) and theoretically calculated (red line) real part of the optical conductivity $\sigma_1$ of NbN films at $T=2.5$K. Theoretical results are obtained using the amplitudes $V_{u/c}$ of the uncorrelated/correlated disorder,  the correlation length $\xi_V$ and the overall normalization factor as fitting parameters. The shaded region shows the standard deviation over different disorder realizations in the calculations. The black line shows the result of Zimmermann {\it et al.}  for disordered superconductors \cite{Zimmermann1991}. 
}
\label{fig:Fig3}
\end{figure}

The optical conductivity of the NbN structure measured over the superconducting temperature range $2.5-12$~K is presented in the Supplemental Material. Here, we focus on $T=2.5$~K, where the contribution of thermally excited quasiparticles is negligible. Figure~\ref{fig:Fig3} shows the absorption spectrum near the expected MB threshold. The Zimmermann result \cite{Zimmermann1991} (black solid line) agrees well with the experimental data at higher frequencies but vanishes sharply below the MB threshold. In contrast, the measured absorption remains finite below the threshold, forming a gradually decaying subgap tail. We note that the calculations determine the spectral shape up to a single overall normalization factor associated with the coupling to the electromagnetic field.

We now compare the experimental results with the microscopic calculations. Guided by the observed structure of the NbN films, we model the disorder potential as $V_i=V_{c,i}+V_{u,i}$, where $V_{c,i}$ and $V_{u,i}$ denote the correlated and uncorrelated components, respectively. Microscopically, the twin structure may affect several electronic parameters; within our model, these effects are captured by an effective spatially correlated potential. The disorder is therefore characterized by three adjustable quantities: the amplitudes $V_c=\overline{|V_{c,j}|}$ and  $V_u=\overline{|V_{u,j}|}$ of the correlated and uncorrelated components, respectively, and the correlation length $\xi_V$ of the former. For $V_u=0.5$, $V_c=1$, and $\xi_V=2\xi_0$, the calculated absorption spectrum [red line in Fig.~\ref{fig:Fig3}] quantitatively reproduces the measured spectral shape over the entire frequency range considered. At high frequencies, it approaches the Zimmermann result, while below the MB threshold it captures the gradually decaying subgap tail.

The quantitative agreement between theory and experiment provides strong evidence linking subgap absorption to spatial correlations in the disorder potential. To specify the role of these correlations and the dependence on the microscopic model parameters, we consider the physically relevant regime $\xi_V>\xi_0$. At higher frequencies, $\omega > 2 \overline \Delta$, the optical response is dominated by short-range scattering from the uncorrelated disorder component, and the calculated spectrum approaches the Zimmermann result \cite{Zimmermann1991}. Within Zimmermann theory, the spectral shape as a function of the scaled frequency $\omega / \Delta$ is controlled by a single scattering parameter $\alpha $, determined by the disorder strength. Although the optical conductivity spectrum generally depends on all model parameters, including the particle density $n$ and coupling strength $U$, its high-frequency part can be reproduced by adjusting only the amplitude $V_u$ of the uncorrelated disorder component.

In contrast, the low-frequency subgap response is governed by the correlated disorder component. Its shape is controlled by two dimensionless parameters, $V_c/V_u$ and $\xi_V/\xi_0$: the former sets the relative magnitude of the subgap absorption, whereas the latter determines the slope of the low-frequency tail. Thus, while $V_u$ controls the high-frequency response, the subgap spectrum directly probes the strength and spatial scale of disorder correlations. As above, frequencies are scaled by $\overline \Delta$, so the absolute value of the average pairing amplitude does not enter the comparison.

Therefore, the absorption spectrum near the MB threshold can be described using only three adjustable parameters, all associated with the disorder potential. This makes the optical response a quantitative probe of disorder correlations, providing access to both their relative strength and characteristic length scale. Fitting the NbN data yields $\xi_V = 2 \xi_0 \sim 10$~nm, in close agreement with the characteristic size of the twin domains independently observed by TEM [Fig.~\ref{fig:exp}(a)].

In conclusion, we have identified spatial correlations of disorder as a microscopic mechanism for subgap optical absorption in disordered $s$-wave superconductors. Disorder correlations organize pairing inhomogeneity into extended regions of suppressed superconductivity that host low-energy quasiparticle states, giving rise to finite optical conductivity below the MB threshold. Crucially, strong uncorrelated disorder can produce pronounced pairing inhomogeneity while preserving a sharp absorption threshold. Thus, subgap absorption is controlled not simply by the strength of disorder or the resulting local pairing inhomogeneity, but by its spatial organization.

Our results extend the established role of disorder correlations in determining the properties of disordered superconductors~\cite{neverov2022,Neverov2024,Neverov2025,Neverov2025_2} to their electrodynamic response. In particular, they identify the disorder correlation length relative to the superconducting coherence length as a key microscopic parameter governing subgap absorption. The quantitative agreement between the correlation length extracted from the THz optical absorption spectrum and the characteristic domain size observed by TEM further establishes terahertz spectroscopy as a probe of mesoscopic disorder correlations. The present analysis applies to $s$-wave superconductors; extending the mechanism to unconventional $d$- and $p$-wave pairing requires a separate treatment and will be addressed elsewhere. More broadly, this framework provides a route toward understanding and controlling subgap dissipation in superconducting materials and devices, with potential implications for improving the quality factors of superconducting resonators and other elements of THz superconducting electronics.

This work was supported by the Russian Science Foundation under Grant No. 26-12-00493, which helped to formulate the research concept, theoretical calculations, and sample design. BPG, ESZ, AM, and VSS acknowledge support from the Russian Science Foundation under Grant No. 23-72-30004, which facilitated the THz measurements. VDN, AVK, and AV acknowledge the use of the HSE University high-performance computing (HPC) facilities for numerical calculations \cite{HPC_HSE}.

\bibliography{bibliography}

\end{document}


\title{Correlated disorder as the microscopic mechanism of subgap absorption in superconductors \\[1ex] Supplemental Material} 

\author{V.~D.~Neverov}

\affiliation{Moscow Institute of Physics and Technology, Dolgoprudny 141700, Russian Federation}
\affiliation{HSE University, Moscow 101000, Russian Federation}
\affiliation{National Research Nuclear University MEPhI, Moscow 115409, Russian Federation}

\author{B.~P.~Gorshunov}
\email{bpgorshunov@gmail.com}
\affiliation{Moscow Institute of Physics and Technology, Dolgoprudny 141700, Russian Federation}
\affiliation{HSE University, Moscow 101000, Russian Federation}

\author{A.~V.~Krasavin}
\email{avkrasavin@gmail.com}
\affiliation{National Research Nuclear University MEPhI, Moscow 115409, Russian Federation}
\affiliation{HSE University, Moscow 101000, Russian Federation}
\affiliation{Moscow Institute of Physics and Technology, Dolgoprudny 141700, Russian Federation}

\author{E.~S.~Zhukova}
\affiliation{Moscow Institute of Physics and Technology, Dolgoprudny 141700, Russian Federation}

\author{A.~V.~Terentiev}
\affiliation{Moscow Institute of Physics and Technology, Dolgoprudny 141700, Russian Federation}

\author{A.~Melentev}
\affiliation{Moscow Institute of Physics and Technology, Dolgoprudny 141700, Russian Federation}
\affiliation{HSE University, Moscow 101000, Russian Federation}

\author{V.~P.~Lenkov}
\affiliation{National Research Nuclear University MEPhI, Moscow 115409, Russian Federation}
\affiliation{HSE University, Moscow 101000, Russian Federation}

\author{M.~V.~Shibalov}
\affiliation{Institute of Nanotechnology of Microelectronics of RAS, Moscow 115487, Russian Federation}

\author{M.~A.~Tarkhov}
\affiliation{Institute of Nanotechnology of Microelectronics of RAS, Moscow 115487, Russian Federation}
\affiliation{Moscow Institute of Physics and Technology, Dolgoprudny 141700, Russian Federation}

\author{V.~S.~Stolyarov}
\email{stolyarov.vs@phystech.edu}
\affiliation{Moscow Institute of Physics and Technology, Dolgoprudny 141700, Russian Federation}
\affiliation{HSE University, Moscow 101000, Russian Federation}

\author{A.~Vagov}
\email{av.vagov@hse.ru}
\affiliation{HSE University, Moscow 101000, Russian Federation}

\maketitle
The temperature dependent THz spectra of the real parts of the conductivity, $\sigma_1(\nu)$ and the dielectric permittivity, $\varepsilon'(\nu)$, of the NbN films on the sapphire substrate were determined from the measured spectra of the complex transmission coefficient $\textrm{Tr}\left(\varepsilon',\sigma_1 \right) e^{i\varphi\left(\varepsilon',\sigma_1 \right)}$ of the three-layer system ``NbN film – Al$_2$O$_3$ substrate – NbN film''. A custom developed software package was used that employs the numerical solution of a system of two nonlinear equations for the amplitude $\textrm{Tr}\left(\varepsilon',\sigma_1 \right)$ and phase $\varphi\left(\varepsilon',\sigma_1 \right)$ with respect to the two unknowns $\varepsilon'$ and $\sigma_1$. The full Fresnel expressions for $\textrm{Tr}\left(\varepsilon',\sigma_1 \right)$ and $\varphi\left(\varepsilon',\sigma_1 \right)$ were used without any approximations (see, e.g.,~\cite{Born1999}). The used two sided film configuration enhances the accuracy of the extracted film parameters, particularly the THz conductivity, which governs the absorption of THz radiation in the SC films. This increased accuracy arises because the plane-parallel substrate, which is transparent to THz radiation, effectively acts as a Fabry–Pérot resonator whose reflectors are the films deposited on its sides. Compared with the more common case of a single film on a substrate, this resonator exhibits a substantially higher Q factor and, consequently, greater sensitivity of the transmitted THz radiation properties to the film parameters, conductivity and permittivity~\cite{Gorshunov2008}.

\begin{figure}[h]
\centering \includegraphics[width=0.46\textwidth]{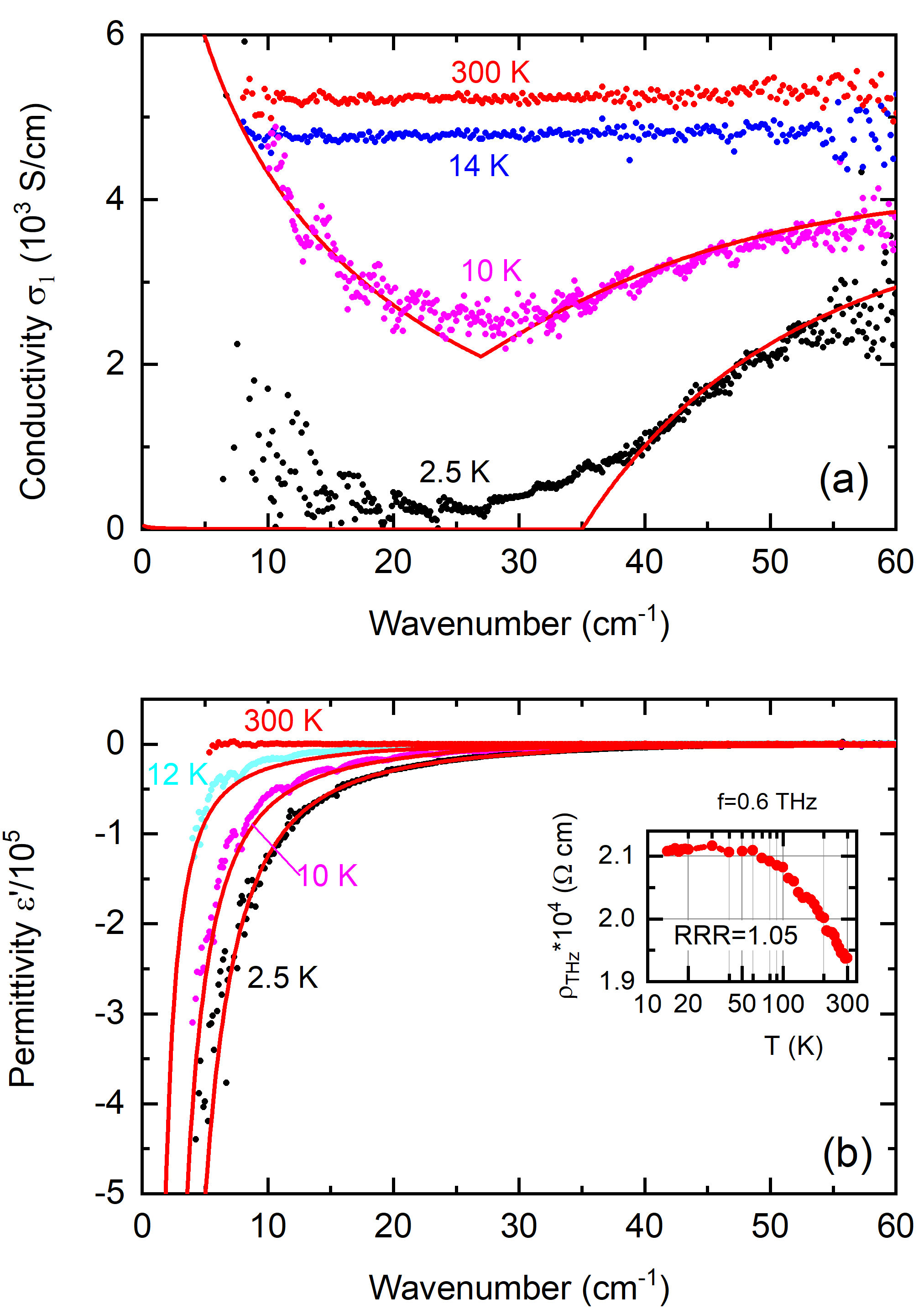}
\caption{Frequency dependence of the real part of THz conductivity (a) and the real part of dielectric permittivity (b) for 10 nm-thick NbN film on sapphire substrate, measured at different temperatures above and below $T_c$. Inset in panel (b) represents temperature dependence of the THz resistivity $\rho_{\textrm{THz}}=1/\sigma_1$ with the residual resistivity ratio $RRR=1.05$ typical for NbN films. Solid lines are the least-square fits with BCS expressions~\cite{Zimmermann1991}.
}
\label{fig:Fig_S1}
\end{figure}

\begin{figure}[h]
\centering \includegraphics[width=0.48\textwidth]{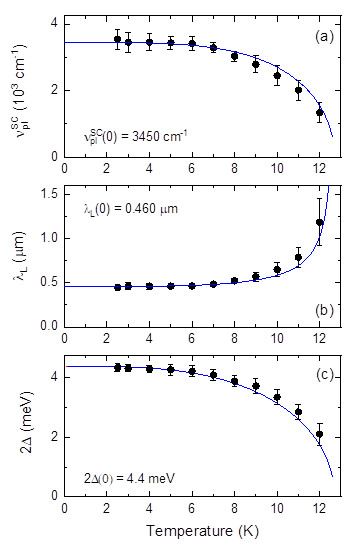}
\caption{Temperature dependence of the (a) plasma frequency of the SC condensate $\nu^{\textrm{SC}}_{\textrm{pl}}$, (b) London penetration depth $\lambda{_L}$ and (c) SC energy gap $2\Delta$ of the NbN films. The solid lines in panels (a) and (b) show the least-square fits using expressions (\ref{S1}) and (\ref{S2}), respectively, of the phenomenological Gorter–Casimir two-fluid model of superconductivity~\cite{Duzer2008}. The solid line in (c) shows the least-square fit with the empirical expression (\ref{S3})~\cite{Carrington2003}.
}
\label{fig:Fig_S2}
\end{figure}

The obtained temperature- and frequency-dependent film properties are presented in Figs.~\ref{fig:Fig_S1} and \ref{fig:Fig_S2}. According to Fig.~\ref{fig:Fig_S1}, in the normal state both the conductivity and permittivity spectra are dispersionless, indicating a metallic type response in the low frequency limit (where the frequency is well below the charge carrier scattering rate) of the Drude conductivity model~\cite{Sokolov1967}. A slight decrease in conductivity upon cooling down to $T_c$, with a residual resistivity ratio $RRR = 1.05$, is typically observed in NbN films. Pronounced changes appear in the spectra when the films enter the SC state. The THz conductivity, which characterizes absorption of THz radiation, is suppressed below $\approx 60 \textrm{cm}^{-1}$ and exhibits a kink corresponding to the SC gap frequency $2\Delta/h$ (here $\Delta$ is the SC energy gap and $h$ is Planck’s constant). The permittivity decreases strongly below $\approx 20 \textrm{cm}^{-1}$  following the relation $\varepsilon'=-\left( \nu^{\textrm{SC}}_{\textrm{pl}}/\nu \right)^2$, which describes the inductive response of SC Cooper pairs condensed under the zero frequency delta function in the conductivity spectrum~\cite{Tinkham1995}. Here, $\nu^{\textrm{SC}}_{\textrm{pl}}$ is the plasma frequency of the SC condensate. At lower frequencies, the large negative values of the permittivity, rather than the conductivity, dominate the transmission coefficient of the structure, thereby giving rise to increased scattering in the experimentally determined conductivity spectra. This scattering increases with decreasing frequency, as the permittivity becomes more and more negative and reaches huge negative values of the order of $-400 000$ at a frequency of about 5 cm$^{-1}$ at $T=2.5$ K.

The solid lines in Fig.~\ref{fig:Fig_S1} show the results of the least squares fitting of the spectra using the BCS expressions derived in~\cite{Zimmermann1991}. The fitting performed allowed us to determine the temperature dependencies of the SC condensate plasma frequency $\nu^{\textrm{SC}}_{\textrm{pl}}$, the London penetration depth $\lambda_L=1/\left( 2\pi \nu^{\textrm{SC}}_{\textrm{pl}} \right)$, and the SC energy gap (see Fig.~\ref{fig:Fig_S2}). The temperature dependencies of $\nu^{\textrm{SC}}_{\textrm{pl}}$ and $\lambda_L$ are in agreement with the expressions of the phenomenological model of two-fluid superconductivity (see, e.g.,~\cite{Duzer2008}):

\begin{equation}
    \nu^{\textrm{SC}}_{\textrm{pl}}(T)=\nu^{\textrm{SC}}_{\textrm{pl}}(0) \sqrt{1-\left( T/T_c \right)^4},
    \label{S1}
\end{equation}

\begin{equation}
    \lambda_L(T)=\frac{\lambda_L(0)}{\sqrt{1-\left( T/T_c \right)^4}}.
    \label{S2}
\end{equation}

The temperature dependencies of the gap energy is well described by the BCS empirical expression~\cite{Carrington2003}

\begin{equation}
    2\Delta(T) \approx 2\Delta (0) \tanh \left\{ 1.82 \left[ 1.081 \left( \frac{T_c}{T}-1 \right)\right]^{0.51} \right\}.
    \label{S3}
\end{equation}

In the above equations, $2\Delta(0)$, $\nu^{\textrm{SC}}_{\textrm{pl}}(0)$, and $\lambda_L(0)$ represent zero-temperature values of the corresponding quantities.

The mechanisms responsible for the pronounced extra absorption of THz radiation observed around the gap frequency $2\Delta/h \approx 35$ cm$^{-1}$ at $T=2.5$ K are discussed in the main text.

\bibliography{bibliography}